\documentclass[authoryear,preprint,review,12pt]{elsarticle}

\usepackage{amssymb}
\usepackage{amsmath}
\usepackage{booktabs}

\journal{World Development}

\begin{document}

\begin{frontmatter}

\title{Does digital capability unlock the resilience value of financial inclusion? Evidence from five waves of the Global Findex}

\author[mccml]{Nur Syazwani Mazlan\corref{cor1}}
\ead{nur.syazwani@monash.edu}
\author[mccml]{Erniel Bayhon Barrios}
\author[mccml]{Lee How Chinh}
\author[mccml]{Hashem Salarzadeh Jenatabadi}
\author[mccml]{Mogana Darshini Ganggayah}
\author[mccml]{Nazirul Hazim A. Khalim}
\author[mccml]{Lieu Bao Chan}
\author[mccml]{Bolun Qu}
\author[mccml]{Shijie Wang}
\author[mccml]{Gian Torreno}

\cortext[cor1]{Corresponding author. Tel.: +60 (3) 5514 6386.}

\affiliation[mccml]{organization={Monash Complex Computational Modelling Laboratory (MCCML), Department of Econometrics and Business Statistics, School of Business, Monash University Malaysia},
            addressline={Jalan Lagoon Selatan},
            city={Bandar Sunway},
            postcode={47500},
            state={Selangor},
            country={Malaysia}}

\begin{abstract}
Access to financial services does not automatically confer the capacity to withstand economic shocks. This paper asks under what conditions financial inclusion translates into financial resilience, defined as the ability to raise emergency funds and smooth consumption when a shock strikes, and what role digital capability plays. Drawing on five waves of the World Bank Global Findex Database (2011 to 2024) for 26,243 card-holding adults across 31 economies observed in every wave, we distinguish saving-based from borrowing-based inclusion and digital payments from digital transfer receipt, and estimate how they interact while accounting for macroeconomic conditions and cross-country and cross-wave differences. Saving-based inclusion is by far the strongest and most stable source of resilience, more than doubling the odds of coping with a shock. Borrowing, by contrast, is generally a marker of vulnerability rather than security, except where households receive wages or government transfers through digital channels, which turns borrowing into a resilience-enhancing instrument. Digital capability has no resilience effect of its own; it works entirely by reshaping the returns to saving and borrowing. Unemployment erodes resilience and growth strengthens it, while inflation has no robust residual effect. These relationships shifted with the COVID-19 pandemic, after which buffers mattered more and leverage increasingly signalled distress. The findings are robust across alternative measurement, specification, and subgroup checks. They suggest that development policy should weigh the composition of inclusion, favouring saving and digital government-to-person payment infrastructure, rather than access alone.
\end{abstract}


\end{frontmatter}

\section{Introduction}
\label{sec:intro}

The global expansion of financial inclusion over the past decade and a half is one of the more visible achievements of development policy. Account ownership has risen steeply across the developing world, propelled by mobile money, government-to-person digital transfers, and the rapid diffusion of low-cost payment technology \citep{demirguckunt2022,klapper2025}. Yet a growing body of evidence suggests that access alone is a poor guarantee of welfare. A substantial share of banked adults worldwide report that they could not raise emergency funds within a month, and the COVID-19 pandemic exposed how thin the financial buffers of newly included households can be \citep{klapper2020,demirguckunt2022}. The question that motivates this paper is therefore not whether people are included, but under what conditions inclusion produces \emph{financial resilience}: the ability to mobilise resources and maintain consumption when hit by a negative shock.

Three gaps in the existing literature shape our contribution. First, most empirical work treats financial inclusion and digital capability either as a single composite construct or as separate, additively entering regressors \citep{koomson2020,verma2025,koomson2026}. This obscures a central theoretical possibility: that digital capability changes the \emph{productivity} of inclusion rather than acting as an independent buffer. If digital rails reduce the informational and transactional frictions that ration credit and raise the cost of formal saving \citep{stiglitz1981}, then the effect of inclusion on resilience should depend on the digital capability of the user, and the dependence need not be symmetric across saving and borrowing.

Second, measurement practice in this literature remains dominated by ad hoc sum scores and unweighted indices \citep{hussain2019,koomson2020}. Survey items differ sharply in how much information they carry about the underlying construct, and item wording changes across Global Findex waves. Ignoring this induces measurement error that attenuates or distorts coefficients, and it prevents scores from being compared across countries and years. We address this by deriving latent trait scores from multidimensional item response theory (IRT) models \citep{chalmers2012}, guided by multiple correspondence analysis \citep{abdi2007} and validated with differential item functioning diagnostics \citep{chalmers2016}. We then show explicitly what is gained relative to conventional sum scoring.

Third, the period spanned by the Findex programme (2011--2024) is not homogeneous. It contains the recovery from the global financial crisis, an unprecedented expansion of digital finance, and the compound shocks of the pandemic, inflation surges, and labour-market disruption. Pooled estimates that average across these regimes may mask economically meaningful instability in the inclusion--resilience relationship. We test formally for structural change around the pandemic and estimate the model separately on either side of the break.

We assemble a harmonised individual-level panel of five Global Findex waves (2011, 2014, 2017, 2021, and 2024) restricted to economies present in every wave, yielding 26,243 card-holding respondents across 31 countries. Micro data are merged with country-year macroeconomic indicators (GDP growth, inflation, unemployment), which are condensed into wave-specific sparse principal components spanning contemporaneous and lagged values \citep{guerraurzola2021}. Financial resilience is measured as the respondent's reported ability to raise emergency funds against a negative shock. The core specification is a pooled logistic regression with country and wave fixed effects, interaction terms between the inclusion and capability dimensions, and standard errors clustered at the country level \citep{white1980}.

Four findings emerge. First, the two dimensions of financial inclusion operate in opposite directions: saving-based inclusion is by far the strongest single predictor of resilience (odds ratio 2.58), while borrowing-based inclusion is associated with lower resilience (odds ratio 0.74), consistent with borrowing acting partly as a marker of financial stress. Second, digital capabilities have no significant direct association with resilience, but they moderate inclusion asymmetrically: digital transfer capacity (receiving wages and government payments digitally) substantially strengthens the resilience payoff of borrowing (interaction odds ratio 1.91), whereas digital payment intensity slightly weakens the payoff of saving. Third, macroeconomic conditions matter in the way consumption-smoothing theory predicts \citep{friedman1957,modigliani1954}: unemployment exposure reduces resilience and favourable growth conditions strengthen it, while inflation has no robust residual effect within countries. Fourth, the structure of the model is not stable over time. A Chow test rejects parameter constancy around the pandemic; before 2020 borrowing and digital capabilities both contributed positively to resilience, whereas after 2020 borrowing switches sign, digital main effects vanish, and the saving coefficient rises by roughly half.

These results carry direct policy content. Inclusion strategies that focus on credit expansion without accompanying digital transfer infrastructure risk enrolling households into instruments that mark, rather than mitigate, vulnerability. Conversely, the pairing of saving instruments with digital government-to-person payment rails appears to be the most reliable route to durable resilience, particularly in crisis regimes.

The remainder of the paper proceeds as follows. Section~\ref{sec:theory} develops the theoretical framework and hypotheses. Section~\ref{sec:data} describes the data, measurement strategy, and econometric specification. Section~\ref{sec:results} presents the main results and the robustness programme. Section~\ref{sec:discussion} discusses the findings in light of the theory, and Section~\ref{sec:conclusion} concludes.

\section{Theoretical framework and hypotheses}
\label{sec:theory}

Financial resilience is shaped by forces operating at three levels: the individual's financial foundation, the macroeconomic environment in which shocks arrive, and the historical regime that conditions how the first two interact. We organise the framework accordingly.

\subsection{Behavioural foundations: financial capability and financial frictions}
\label{subsec:behav}

The financial capability framework holds that welfare outcomes such as resilience arise from the combination of \emph{access} to appropriate financial services and the \emph{knowledge and skill} to use them \citep{sherraden2013}. Access without capability produces dormant accounts; capability without access produces unrealised intentions. Cross-country evidence bears out both halves of this claim: ownership and use of formal accounts respond systematically to account costs, physical proximity, and the strength of legal and political institutions \citep{allen2016}; financial literacy raises both access and active use \citep{grohmann2018}; and where formal credit remains thin --- as in China --- poorer and less educated users substitute towards informal finance \citep{fungacova2015}. Empirically, active engagement with formal saving instruments is repeatedly found to be the component of inclusion most closely associated with the ability to raise emergency funds \citep{klapper2020,hamid2023,verma2025}, while multidimensional inclusion reduces poverty and vulnerability more broadly \citep{koomson2020,jiang2022,liu2023}. These gains are unevenly distributed: women face distinct constraints on formal access \citep{ghosh2017}, benefit disproportionately when inclusion does reach them \citep{swamy2014}, and take up digital financial services partly through community norms and peer influence \citep{arora2026} --- patterns that motivate the subgroup analysis below.

The capability framework alone, however, cannot explain why many account holders remain fragile. Financial friction theory supplies the missing mechanism. \citet{stiglitz1981} showed that asymmetric information and transaction costs cause credit markets to ration precisely those users whose need for smoothing finance is greatest; analogous frictions raise the effective cost of formal saving for low-balance customers. Digital capabilities enter here not as a separate asset but as a friction-reducing technology: digital footprints improve screening, digital rails collapse the cost of geographic distance, and instant transfer systems provide liquidity when shocks strike \citep{vik2024,wang2023,daud2023,kouladoum2022,adel2024}. The most direct evidence for the friction-reducing mechanism comes from mobile money and digital credit. Mobile money users in Tanzania fully smooth consumption after village-level shocks that leave non-users with six to seven per cent consumption losses \citep{riley2018}; adoption raises rural households' consumption through cheaper and more frequent remittances \citep{munyegera2016}; digital loans in Kenya make households measurably less likely to forgo expenses when shocks arrive \citep{suri2021}; and mobile money amplifies the welfare gains of inclusion for disadvantaged users \citep{ndri2020}. The technology is not unambiguously benign, however: the same reduction in frictions that broadens credit participation can pull households into over-indebtedness and financial distress \citep{yue2022}.

Complementary evidence operates at more aggregate levels. Digital financial inclusion strengthens resilience through saving and enterprise channels in Sub-Saharan Africa \citep{koomson2026,kasshanna2022}, comparative foresight work on Thailand and Vietnam shows digital finance and human capital coevolving to shape resilience \citep{amonhaemanon2026}, and regional studies from China link digital finance to economic resilience via innovation and consumption \citep{yang2024,zou2024,mao2023}. At the level of the financial system, inclusion is associated with greater bank stability \citep{ahamed2019}, and financial access reduces income inequality where ICT penetration is sufficient \citep{tchamyou2019}.

Two implications follow. The effect of inclusion on resilience should be heterogeneous across its dimensions, because saving builds buffers whereas borrowing may either finance smoothing or signal distress \citep{verma2025,hussain2019}. And the effect of inclusion should be conditional on digital capability, since capability determines how much friction the user actually faces. Crucially, there is no theoretical reason to expect this moderation to be symmetric: frictions bind most tightly in credit markets, where information asymmetries are severest, so digital capability should matter most for the borrowing dimension.

This yields our first three hypotheses. \textbf{H1:} saving-based financial inclusion increases financial resilience. \textbf{H2:} borrowing-based financial inclusion is negatively associated with financial resilience. \textbf{H3:} digital capabilities moderate the inclusion--resilience relationship asymmetrically, with the strongest complementarity operating through the borrowing dimension.

\subsection{Macroeconomic conditions and consumption smoothing}
\label{subsec:macro}

At the aggregate level, resilience is usefully read as the household analogue of consumption smoothing. In the permanent-income and life-cycle traditions \citep{friedman1957,modigliani1954}, households absorb temporary shocks by drawing on buffers accumulated out of permanent income. Macroeconomic conditions shift both the incidence of shocks and the real value of buffers. Unemployment represents the canonical sudden income shock and should reduce resilience \citep{kulshreshtha2023}. Inflation erodes the purchasing power of nominal savings and raises living costs, changing the real return on buffer-holding; in heavily leveraged populations it may simultaneously erode the real burden of debt \citep{bottazzi2023}. Income levels and growth shape the capacity to accumulate wealth in the first place \citep{liu2026,wang2022,neaime2018,khan2022}. \textbf{H4:} macroeconomic conditions --- unemployment, inflation, and growth --- exert systematic effects on individual financial resilience beyond individual characteristics.

\subsection{Dynamic contextual conditions and structural change}
\label{subsec:phases}

The relationship between financial inclusion, digital capability, and financial resilience is unlikely to be time-invariant. The sample period spans three distinct institutional and macroeconomic regimes. In the post-crisis recovery years (2011--2014), the expansion in financial inclusion was driven primarily by policy-led account penetration, while digital infrastructure remained limited, implying that resilience should have depended largely on conventional access channels. During the digital finance diffusion phase (2014--2019), the rapid adoption of mobile banking, fintech services, and digital payments increased the functional value of financial access, suggesting that digital capability could increasingly complement and amplify the resilience effects of inclusion. From 2020 onwards, a shock regime characterised by the COVID-19 pandemic, inflationary pressures, and labour-market disruptions heightened liquidity needs and consumption-smoothing demands, potentially altering the relative contributions of saving- and borrowing-based inclusion to resilience \citep{demirguckunt2022,kulshreshtha2023,jalili2025}. Accordingly, the inclusion--resilience relationship should be modelled as regime-dependent rather than stable over time. \textbf{H5:} the parameters linking inclusion, digital capability, and resilience exhibit structural change around the COVID-19 pandemic.

\section{Data and methodology}
\label{sec:data}

\subsection{Micro data: the Global Findex panel of waves}
\label{subsec:micro}

Individual-level data come from the five available waves of the World Bank Global Findex Database, fielded in 2011, 2014, 2017, 2021, and 2024 \citep{demirguckunt2022,klapper2025}. Because question codes change across waves, we constructed a cross-wave mapping table for every item (Table~\ref{tab:items}). The outcome, financial resilience ($FR$), equals one if the respondent reports being able to come up with emergency funds in the event of a negative shock, and zero otherwise. Financial inclusion is captured by five behavioural items (formal saving, informal saving, borrowing from a financial institution, from family or friends, and from informal sources) and digital capability by five items (online transactions, receiving money digitally, paying utilities digitally, receiving government transfers digitally, and receiving wages digitally).

\begin{table}[t]
\centering
\small
\begin{tabular}{llp{5.6cm}ccccc}
\toprule
Code & Construct & Description & 2011 & 2014 & 2017 & 2021 & 2024 \\
\midrule
fi1 & Fin.\ inclusion & Saved money in informal institution & q13b & q18b & fin17b & fin17b & fin17c \\
fi2 & Fin.\ inclusion & Saved money in formal institution & q13a & q18a & fin17a & fin17a & fin17a \\
fi3 & Fin.\ inclusion & Borrowed from financial institution & q14a & q21a & fin22a & fin22a & fin22a \\
fi4 & Fin.\ inclusion & Borrowed from friends or family & q14c & q21c & fin22b & fin22b & fin22b \\
fi5 & Fin.\ inclusion & Borrowed from informal institution & q14e & q21d & fin22c & fin22c & fin22c \\
dc1 & Digital cap. & Used e-service for online transactions & q15a1b & q27c & fin27b & fin27c2 & fin28 \\
dc2 & Digital cap. & Used e-service to receive money & q15a1c & q29c & fin29b & fin29c2 & fin29 \\
dc3 & Digital cap. & Used e-service to pay utilities & q15a1a & q31c & fin31b & fin31b & fin31b \\
dc4 & Digital cap. & Received government transfer digitally & q9b & q40d & fin39b & fin39b & fin39b \\
dc5 & Digital cap. & Received wage digitally & q9a & q36d & fin34b & fin34b & fin34b \\
fr & Fin.\ resilience & Financial buffer against negative shock & q12b & q25 & fin25 & fin24a & fin24a \\
\bottomrule
\end{tabular}
\caption{Measurement items and cross-wave question mapping, Global Findex 2011--2024. The 2024 wave corresponds to the Global Findex 2025 release \citep{klapper2025}.}
\label{tab:items}
\end{table}

Harmonisation followed four steps. Binary items were recoded to 1/0, with ``don't know'' and refusal codes excluded listwise. To hold the population of digitally exposed users comparable across waves, the sample is restricted to respondents holding a debit or credit card. Countries were retained only if present in all five waves with at least 30 valid observations per country-wave cell, producing a balanced set of 31 economies. Remaining item nonresponse in age, education, and income was addressed by within-country median imputation.\footnote{The Global Findex is fielded under a complex survey design with sampling weights. The latent (item response theory) scores used throughout are calibrated with the Findex sampling weights. The regression estimates are reported unweighted: the quantities of interest are conditional behavioural associations and interaction mechanisms \emph{within} the card-holding subpopulation rather than nationally representative prevalences, and country and wave fixed effects absorb design features that operate at the country-wave level, so identification rests on within-country-wave variation in individual behaviour rather than on population totals.} The final estimation sample contains 26,243 respondents. Individual controls comprise age, gender, education, and within-economy income quintile, with education and income entered as categorical dummies to avoid imposing linearity. Gender is recorded in the Findex survey as a binary respondent characteristic (female/male) and is used here as reported; we treat observed gender differences as a socially patterned dimension of heterogeneity rather than a biological attribute, and examine them explicitly in the subgroup analysis of Section~\ref{subsec:subgroups}.

Table~\ref{tab:prevalence} reports the country composition of the sample and the prevalence of financial resilience, which averages 55.6\% overall and ranges from about 40\% in Georgia to about 72\% in China.

\begin{table}[t]
\centering
\small
\begin{tabular}{llrrr@{\hspace{1.2em}}llrrr}
\toprule
ISO & Country & $N$ & FR=1 & Prev. & ISO & Country & $N$ & FR=1 & Prev. \\
\midrule
ALB & Albania        & 294   & 145   & 0.49 & KEN & Kenya          & 229   & 136   & 0.59 \\
ARG & Argentina      & 1,131 & 559   & 0.49 & MEX & Mexico         & 477   & 262   & 0.55 \\
BGR & Bulgaria       & 671   & 428   & 0.64 & MKD & N.\ Macedonia  & 966   & 509   & 0.53 \\
BIH & Bosnia \& Herz. & 541  & 316   & 0.58 & MUS & Mauritius      & 1,170 & 654   & 0.56 \\
BRA & Brazil         & 1,229 & 591   & 0.48 & MYS & Malaysia       & 864   & 571   & 0.66 \\
BWA & Botswana       & 501   & 246   & 0.49 & PAN & Panama         & 399   & 226   & 0.57 \\
CHN & China          & 3,748 & 2,686 & 0.72 & PER & Peru           & 452   & 271   & 0.60 \\
COL & Colombia       & 412   & 220   & 0.53 & POL & Poland         & 1,082 & 729   & 0.67 \\
CRI & Costa Rica     & 698   & 396   & 0.57 & SAU & Saudi Arabia   & 1,092 & 595   & 0.54 \\
DOM & Dominican Rep. & 382   & 230   & 0.60 & SRB & Serbia         & 939   & 472   & 0.50 \\
ECU & Ecuador        & 397   & 198   & 0.50 & THA & Thailand       & 457   & 212   & 0.46 \\
GAB & Gabon          & 239   & 167   & 0.70 & TUR & T\"urkiye      & 1,799 & 790   & 0.44 \\
GEO & Georgia        & 461   & 186   & 0.40 & UKR & Ukraine        & 1,032 & 556   & 0.54 \\
HRV & Croatia        & 1,570 & 789   & 0.50 & VEN & Venezuela, RB  & 1,099 & 495   & 0.45 \\
IND & India          & 525   & 276   & 0.53 & ZAF & South Africa   & 769   & 403   & 0.52 \\
KAZ & Kazakhstan     & 618   & 284   & 0.46 &     & \textbf{Total} & \textbf{26,243} & \textbf{14,598} & \textbf{0.556} \\
\bottomrule
\end{tabular}
\caption{Sample composition and prevalence of financial resilience by country (pooled over five waves).}
\label{tab:prevalence}
\end{table}

\subsection{Measurement: latent scores from item response theory}
\label{subsec:irt}

Rather than aggregating heterogeneous binary indicators into additive indices, we modelled the underlying latent constructs explicitly. We first used multiple correspondence analysis \citep{abdi2007} to assess dimensionality and identify item clustering. Eigenvalue and scree-plot diagnostics supported a two-factor structure for both financial inclusion and digital capability, while indicating that dc3 (utility payments) and fi5 (informal borrowing) do not load coherently and should be excluded. We then estimated two-dimensional IRT models with the \texttt{mirt} package \citep{chalmers2012}, following reporting practice recommended by \citet{foster2017}. For financial inclusion, the first latent dimension captures saving-based inclusion (fi1, fi2) and the second borrowing-based inclusion (fi3, fi4); for digital capability, the first dimension reflects digital payments (dc1, dc2), while the second captures digital transfer receipt and use (dc4, dc5). Model fit was satisfactory in both cases, with RMSEA values of 0.063 for financial inclusion and 0.068 for digital capability, both below the conventional 0.08 threshold. The resulting factor scores --- $FI_1$ (saving), $FI_2$ (borrowing), $DC_1$ (digital payments), and $DC_2$ (digital transfers) --- were standardised and entered into the regression models as continuous latent variables.

The IRT approach earns its complexity in three ways, documented in Section~\ref{subsec:measurement} and Appendix~\ref{app:irt}. Estimated discrimination parameters vary widely across items (from roughly 1.0 for borrowing items to 4.0 for digital payment items), directly contradicting the equal-weight assumption embedded in sum scores. Differential item functioning tests \citep{chalmers2016} reject parameter equivalence across countries for every item, implying that unmodelled sum scores are not comparable across settings, whereas IRT calibration places respondents on a common latent metric. And the latent-variable formulation propagates measurement information into the regression rather than discarding it.

\subsection{Macro data and sparse principal components}
\label{subsec:macropca}

Country-year values of GDP growth, inflation, and unemployment were drawn from the World Bank World Development Indicators, supplemented by alternative official sources for eleven economies with gaps. Each survey wave was matched to a two-year macro window comprising the survey year and the year preceding it (2010--2011, 2013--2014, 2016--2017, 2020--2021, and 2023--2024), so that contemporaneous and one-year-lagged conditions enter jointly. Restricting the window to a single lag keeps every value observed rather than projected and produced markedly more stable macro components than longer distributed-lag windows.

To avoid entering six highly collinear regressors, we sought a low-dimensional representation. Bartlett tests confirm significant correlation between contemporaneous and lagged values throughout ($p<0.001$), while Kaiser--Meyer--Olkin statistics sit at their two-variable boundary value of 0.5, so classical factor analysis is poorly supported. We therefore applied sparse principal component analysis \citep{guerraurzola2021}, which zeroes negligible loadings and is better behaved under the serial dependence that characterises macro series. One sparse component per indicator per wave window was extracted from the standardised values, yielding three country-wave scores denoted $\mathit{INF}_{ct}$, $\mathit{UEM}_{ct}$, and $\mathit{GDP}_{ct}$ for inflation, unemployment, and GDP growth, respectively.

\subsection{Empirical specification}
\label{subsec:model}

The baseline model is a pooled logistic regression for respondent $i$ in country $c$ at wave $t$:
\begin{equation}
\label{eq:main}
\Pr(FR_{ict}=1) = \Lambda\Big( \beta_1 FI_{1,ict} + \beta_2 FI_{2,ict} + \beta_3 DC_{1,ict} + \beta_4 DC_{2,ict}
+ \beta_5 FI_{1,ict} \times DC_{1,ict} \phantom{\Big)}
\end{equation}
\begin{equation*}
\phantom{\Pr(FR=1)=\Lambda\Big(} + \beta_6 FI_{2,ict} \times DC_{2,ict}
+ \boldsymbol{\gamma}' \mathbf{M}_{ct} + \boldsymbol{\delta}' \mathbf{X}_{ict} + \mu_c + \lambda_t \Big),
\end{equation*}
where $\Lambda(\cdot)$ is the logistic function, $\mathbf{M}_{ct}$ stacks the three macroeconomic components (indexed $ct$ because they are common to all respondents in a country-wave), $\mathbf{X}_{ict}$ contains age, gender, education dummies, and income-quintile dummies, and $\mu_c$ and $\lambda_t$ are country and wave fixed effects. The interaction coefficients $\beta_5$ and $\beta_6$ carry the moderation hypotheses. Because macroeconomic regressors vary only at the country-wave level and logistic maximum likelihood can understate sampling variability in richly parameterised models \citep{sur2019}, inference throughout uses heteroskedasticity-consistent (HC1) standard errors clustered at the country level \citep{white1980}.

Robustness is assessed at three levels. At the measurement level, the model is re-estimated with standardised sum scores in place of IRT traits. At the specification level, mixed-effects logistic models replace country or wave fixed effects with random intercepts \citep{bates2015,austin2020}. At the population level, the model is re-estimated within gender and income subgroups \citep{sakyinyarko2022,perrin2026}, and structural stability across the pandemic is examined with a Chow test and split-sample estimation.

\section{Results}
\label{sec:results}

\subsection{Model estimates}
\label{subsec:main}

Table~\ref{tab:main} reports the baseline regression estimates. As hypothesised, the two dimensions of financial inclusion exert effects in opposite directions. The latent saving trait is positively and strongly associated with financial resilience: a one-unit increase in the trait increases the odds of resilience by a factor of 2.58 ($\beta = 0.946$, $p < 0.001$). This is the largest coefficient in the model and provides strong evidence in support of H1. By contrast, the borrowing trait is negatively associated with resilience and estimated with high precision ($\beta = -0.300$, odds ratio 0.74, $p < 0.001$). The result supports H2, implying that, after controlling for saving behaviour and demographic factors, borrowing is associated with lower financial resilience, consistent with the interpretation that borrowing partly captures pre-existing financial stress rather than improved access to financial resources.

\begin{table}[t]
\centering
\small
\begin{tabular}{lrrr}
\toprule
 & Estimate & Robust SE & Odds ratio \\
\midrule
\multicolumn{4}{l}{\emph{Financial inclusion (IRT traits)}} \\
$FI_1$: saving & $0.946^{***}$ & 0.033 & 2.577 \\
$FI_2$: borrowing & $-0.300^{***}$ & 0.034 & 0.741 \\
\multicolumn{4}{l}{\emph{Digital capabilities (IRT traits)}} \\
$DC_1$: digital payments & 0.049 & 0.032 & 1.051 \\
$DC_2$: digital transfers & $-0.002$ & 0.038 & 0.998 \\
\multicolumn{4}{l}{\emph{Interactions}} \\
$FI_1 \times DC_1$ & $-0.144^{**}$ & 0.049 & 0.866 \\
$FI_2 \times DC_2$ & $0.649^{***}$ & 0.071 & 1.914 \\
\multicolumn{4}{l}{\emph{Macroeconomic components (sparse PCA)}} \\
Inflation & $-0.008$ & 0.012 & 0.992 \\
Unemployment & $-0.062^{**}$ & 0.022 & 0.940 \\
GDP growth & $0.037^{*}$ & 0.017 & 1.038 \\
\multicolumn{4}{l}{\emph{Individual controls}} \\
Age & $0.008^{***}$ & 0.001 & 1.008 \\
Male & $0.153^{***}$ & 0.030 & 1.166 \\
Education: secondary & $0.374^{***}$ & 0.056 & 1.454 \\
Education: tertiary or more & $0.776^{***}$ & 0.060 & 2.173 \\
Income quintile 2 & $0.241^{***}$ & 0.066 & 1.272 \\
Income quintile 3 & $0.406^{***}$ & 0.063 & 1.500 \\
Income quintile 4 & $0.634^{***}$ & 0.060 & 1.886 \\
Income quintile 5 & $0.959^{***}$ & 0.058 & 2.610 \\
Constant & $-4.213^{***}$ & 0.180 & \\
\midrule
Country fixed effects & \multicolumn{3}{c}{Yes} \\
Wave fixed effects & \multicolumn{3}{c}{Yes} \\
Observations & \multicolumn{3}{c}{26,243} \\
Countries & \multicolumn{3}{c}{31} \\
\bottomrule
\end{tabular}
\caption{Pooled logistic regression of financial resilience, Global Findex 2011--2024. Estimates are log-odds coefficients; standard errors are heteroskedasticity-consistent (HC1) and clustered by country. Reference categories: female, primary education or less, income quintile 1, wave 2011. Residual education codes are included but not reported. $^{***}p<0.001$, $^{**}p<0.01$, $^{*}p<0.05$.}
\label{tab:main}
\end{table}

Neither dimension of digital capability exhibits a statistically significant direct association with financial resilience ($p = 0.128$ and $p = 0.952$). Instead, their influence operates through interaction effects, with the results revealing a pronounced asymmetry, consistent with H3. The interaction between borrowing and digital transfers is positive, economically sizeable, and highly significant ($\beta = 0.649$, odds ratio 1.91, $p < 0.001$). This implies that, among respondents who receive wages, government transfers, or other income through digital channels, borrowing is no longer associated with greater financial vulnerability and may instead contribute positively to resilience. By contrast, the interaction between saving and digital payments is negative and comparatively modest in magnitude ($\beta = -0.144$, $p < 0.01$), indicating that more intensive use of digital payment instruments slightly dilutes the resilience-enhancing effect of saving. Collectively, these findings suggest that digital financial capability functions primarily as a moderator of financial behaviours rather than as a direct determinant of resilience.

The macroeconomic factors largely conform to the predictions of consumption-smoothing theory, providing support for H4. Adverse unemployment conditions are associated with lower financial resilience: a one-standard-deviation increase in the unemployment component reduces the odds of resilience by approximately 6\% (odds ratio 0.940), consistent with the canonical income-shock mechanism whereby labour-market deterioration constrains households' ability to maintain consumption and meet financial obligations. Conversely, more favourable growth conditions increase the odds of resilience by around 4\% (odds ratio 1.038), reflecting the role of economic expansion in enhancing income prospects and facilitating buffer accumulation. In contrast, the inflation component is statistically indistinguishable from zero once country and survey-wave heterogeneity are accounted for. This null effect suggests that, within this card-holding population, the adverse impact of inflation on purchasing power and savings is broadly offset by its potential debt-eroding effects, resulting in no discernible net association with financial resilience.

The estimated effects of the individual-level controls are broadly consistent with findings in the financial resilience literature. Education and income emerge as particularly important predictors, with both variables exhibiting clear monotonic gradients. Respondents with tertiary education have more than twice the odds of financial resilience relative to those with primary schooling, while those in the highest income quintile exhibit odds of resilience approximately 2.6 times those of individuals in the lowest quintile. These results highlight the importance of socioeconomic resources in facilitating precautionary saving, access to financial services, and the accumulation of financial buffers \citep{klapper2020,hamid2023,kulshreshtha2023}. Age exerts a positive, albeit economically modest, effect on resilience, suggesting incremental gains in financial capacity over the life course. Finally, a significant gender gap remains evident in the pooled estimates, with men displaying higher conditional resilience than women. This finding echoes previous cross-country evidence on gender disparities in financial resilience and serves as a motivation for the heterogeneity analysis later in the paper \citep{klapper2020}.

\subsection{Measurement robustness: IRT versus sum scores}
\label{subsec:measurement}

Table~\ref{tab:irtindex} assesses the robustness of the baseline model by replacing the IRT-derived latent traits with standardised additive indices constructed from the same underlying items. The overall pattern of coefficients remains largely unchanged, with the estimated signs and levels of statistical significance broadly consistent across specifications. This similarity is reassuring, as it indicates that the substantive conclusions do not depend on the choice of measurement approach. At the same time, the differences between the two specifications are instructive. Relative to the latent-trait model, the sum-score specification yields weaker estimates for the digital capability variables: both the direct effects and the saving-by-payments interaction are attenuated toward zero, while the borrowing-by-transfers interaction declines markedly from 0.649 to 0.172 in log-odds terms. This attenuation is expected when equal weights are imposed on indicators that differ substantially in their estimated discriminatory power. As shown in Appendix~\ref{app:irt}, the discrimination parameters of the retained items vary by a factor of two to four, implying that simple additive indices introduce non-trivial measurement error by treating unequally informative items as equivalent.

\begin{table}[t]
\centering
\small
\begin{tabular}{lrrrr}
\toprule
 & \multicolumn{2}{c}{IRT traits (baseline)} & \multicolumn{2}{c}{Standardised sum scores} \\
\cmidrule(lr){2-3}\cmidrule(lr){4-5}
 & Estimate & Robust SE & Estimate & Robust SE \\
\midrule
$FI_1$: saving & $0.946^{***}$ & 0.033 & $0.547^{***}$ & 0.018 \\
$FI_2$: borrowing & $-0.300^{***}$ & 0.034 & $-0.142^{***}$ & 0.016 \\
$DC_1$: digital payments & 0.049 & 0.032 & 0.030 & 0.019 \\
$DC_2$: digital transfers & $-0.002$ & 0.038 & $-0.004$ & 0.021 \\
$FI_1 \times DC_1$ & $-0.144^{**}$ & 0.049 & $-0.047^{**}$ & 0.015 \\
$FI_2 \times DC_2$ & $0.649^{***}$ & 0.071 & $0.172^{***}$ & 0.019 \\
Inflation & $-0.008$ & 0.012 & $-0.007$ & 0.012 \\
Unemployment & $-0.062^{**}$ & 0.022 & $-0.063^{**}$ & 0.022 \\
GDP growth & $0.037^{*}$ & 0.017 & $0.036^{*}$ & 0.017 \\
\midrule
Individual controls & \multicolumn{2}{c}{Yes} & \multicolumn{2}{c}{Yes} \\
Country and wave FE & \multicolumn{2}{c}{Yes} & \multicolumn{2}{c}{Yes} \\
Observations & \multicolumn{2}{c}{26,243} & \multicolumn{2}{c}{26,243} \\
\bottomrule
\end{tabular}
\caption{Measurement robustness: IRT latent traits versus standardised sum scores. Both models include the full set of individual controls and country and wave fixed effects; HC1 standard errors clustered by country. $^{***}p<0.001$, $^{**}p<0.01$, $^{*}p<0.05$.}
\label{tab:irtindex}
\end{table}

Further evidence in favour of the latent-trait approach comes from the differential item functioning (DIF) analysis. Tests reject cross-country parameter invariance for all eight retained items, indicating that the relationship between observed responses and the underlying constructs differs systematically across national contexts. By explicitly modelling item-specific discrimination and cross-country response heterogeneity, the IRT framework provides a more defensible basis for pooled cross-country estimation. Taken together, the results suggest that while conventional sum scores are sufficient to reproduce the qualitative direction of the findings, they systematically attenuate the interaction effects and therefore understate the moderating role of digital capability that lies at the core of the paper's theoretical argument.

\subsection{Specification robustness: multilevel models}
\label{subsec:multilevel}

Table~\ref{tab:multilevel} replaces, in turn, the country fixed effects with a country random intercept and the wave fixed effects with a wave random intercept \citep{bates2015}. The core coefficients are essentially unchanged: saving remains near 0.95, borrowing near $-0.30$, the borrowing-by-transfers interaction near 0.65, and the saving-by-payments interaction near $-0.14$. The unemployment and growth components retain their signs and significance in both specifications, with somewhat smaller magnitudes under the country random intercept, and inflation remains insignificant throughout. The stability of the estimates across fixed- and random-effects treatments of the hierarchical structure indicates that the results are not an artefact of how country and time heterogeneity are absorbed.

\begin{table}[t]
\centering
\small
\begin{tabular}{lrrrr}
\toprule
 & \multicolumn{2}{c}{Random intercept: country} & \multicolumn{2}{c}{Random intercept: wave} \\
\cmidrule(lr){2-3}\cmidrule(lr){4-5}
 & Estimate & SE & Estimate & SE \\
\midrule
$FI_1$: saving & $0.945^{***}$ & 0.031 & $0.946^{***}$ & 0.031 \\
$FI_2$: borrowing & $-0.301^{***}$ & 0.032 & $-0.300^{***}$ & 0.032 \\
$DC_1$: digital payments & 0.045 & 0.032 & 0.049 & 0.032 \\
$DC_2$: digital transfers & $-0.007$ & 0.037 & $-0.004$ & 0.038 \\
$FI_1 \times DC_1$ & $-0.146^{**}$ & 0.046 & $-0.144^{**}$ & 0.046 \\
$FI_2 \times DC_2$ & $0.648^{***}$ & 0.062 & $0.649^{***}$ & 0.062 \\
Inflation & $-0.014$ & 0.011 & $-0.008$ & 0.012 \\
Unemployment & $-0.042^{*}$ & 0.019 & $-0.062^{**}$ & 0.021 \\
GDP growth & $0.041^{*}$ & 0.017 & $0.037^{*}$ & 0.017 \\
\midrule
Individual controls & \multicolumn{2}{c}{Yes} & \multicolumn{2}{c}{Yes} \\
Fixed effects & \multicolumn{2}{c}{Wave} & \multicolumn{2}{c}{Country} \\
Observations & \multicolumn{2}{c}{26,243} & \multicolumn{2}{c}{26,243} \\
\bottomrule
\end{tabular}
\caption{Specification robustness: mixed-effects logistic regressions with random intercepts by country and by wave. $^{***}p<0.001$, $^{**}p<0.01$, $^{*}p<0.05$.}
\label{tab:multilevel}
\end{table}

\subsection{Subgroup analysis: gender and income}
\label{subsec:subgroups}

Table~\ref{tab:subgroups} re-estimates the model separately for men and women and for lower (quintiles 1--3) and upper (quintiles 4--5) income groups. The architecture of the results survives in every subsample: saving strongly protective, borrowing negatively associated, digital main effects insignificant (with one marginal exception), and the borrowing-by-transfers complementarity large and highly significant (0.62--0.70 across subgroups).

\begin{table}[t]
\centering
\footnotesize
\begin{tabular}{lrrrrrrrr}
\toprule
 & \multicolumn{2}{c}{Male} & \multicolumn{2}{c}{Female} & \multicolumn{2}{c}{Income Q1--Q3} & \multicolumn{2}{c}{Income Q4--Q5} \\
\cmidrule(lr){2-3}\cmidrule(lr){4-5}\cmidrule(lr){6-7}\cmidrule(lr){8-9}
 & Est. & SE & Est. & SE & Est. & SE & Est. & SE \\
\midrule
$FI_1$: saving & $0.867^{***}$ & 0.047 & $1.023^{***}$ & 0.046 & $0.981^{***}$ & 0.051 & $0.961^{***}$ & 0.043 \\
$FI_2$: borrowing & $-0.279^{***}$ & 0.048 & $-0.356^{***}$ & 0.048 & $-0.305^{***}$ & 0.052 & $-0.316^{***}$ & 0.044 \\
$DC_1$: payments & 0.064 & 0.049 & 0.042 & 0.044 & 0.023 & 0.052 & $0.084^{*}$ & 0.043 \\
$DC_2$: transfers & 0.064 & 0.054 & $-0.076$ & 0.055 & $-0.035$ & 0.062 & 0.025 & 0.049 \\
$FI_1 \times DC_1$ & $-0.159^{*}$ & 0.073 & $-0.128$ & 0.066 & $-0.103$ & 0.080 & $-0.181^{**}$ & 0.063 \\
$FI_2 \times DC_2$ & $0.696^{***}$ & 0.100 & $0.621^{***}$ & 0.102 & $0.649^{***}$ & 0.111 & $0.639^{***}$ & 0.090 \\
Inflation & $-0.009$ & 0.018 & $-0.007$ & 0.017 & 0.021 & 0.020 & $-0.021$ & 0.016 \\
Unemployment & $-0.054$ & 0.032 & $-0.065^{*}$ & 0.032 & $-0.022$ & 0.035 & $-0.067^{*}$ & 0.030 \\
GDP growth & 0.046 & 0.024 & 0.023 & 0.024 & $0.070^{*}$ & 0.028 & 0.034 & 0.022 \\
\midrule
Controls, country \& wave FE & \multicolumn{2}{c}{Yes} & \multicolumn{2}{c}{Yes} & \multicolumn{2}{c}{Yes} & \multicolumn{2}{c}{Yes} \\
\bottomrule
\end{tabular}
\caption{Subgroup analyses by gender and by income group. All models include the applicable individual controls and country and wave fixed effects; HC1 standard errors clustered by country. $^{***}p<0.001$, $^{**}p<0.01$, $^{*}p<0.05$.}
\label{tab:subgroups}
\end{table}

The heterogeneity that does appear is instructive. The saving effect is somewhat larger for women (1.02 versus 0.87), and borrowing is more strongly associated with vulnerability among women as well ($-0.36$ versus $-0.28$), while the borrowing-by-transfers complementarity is somewhat larger for men (0.70 versus 0.62); against the pronounced gender differences in levels documented in the inclusion literature \citep{ghosh2017,sakyinyarko2022,perrin2026,arora2026}, the core mechanisms are strikingly uniform across genders. Across income groups, the negative saving-by-payments interaction concentrates in the upper-income sample ($-0.181$, $p < 0.01$), where digital payments also show a weak positive direct effect; for lower-income respondents both are small and insignificant. The macro components, precisely estimated in the pooled model, are largely muted within subsamples --- unemployment retains significance for women and upper-income respondents, growth for lower-income respondents --- a pattern consistent with the pooled macro effects being identified from the full cross-wave variation rather than from any single stratum.

\subsection{Structural change around the pandemic}
\label{subsec:covid}

A Chow test on the pooled specification rejects parameter constancy between the pre-pandemic waves (2011, 2014, 2017) and the pandemic-era waves (2021, 2024) at any conventional level ($p < 0.001$). Table~\ref{tab:covid} reports the split-sample estimates, which reveal a reordering of the resilience production function rather than a uniform shift, supporting H5.

\begin{table}[t]
\centering
\small
\begin{tabular}{lrrrrrr}
\toprule
 & \multicolumn{3}{c}{Pre-COVID (2011--2017)} & \multicolumn{3}{c}{Post-COVID (2021--2024)} \\
\cmidrule(lr){2-4}\cmidrule(lr){5-7}
 & Estimate & SE & OR & Estimate & SE & OR \\
\midrule
$FI_1$: saving & $0.705^{***}$ & 0.051 & 2.023 & $1.104^{***}$ & 0.045 & 3.016 \\
$FI_2$: borrowing & $0.124^{*}$ & 0.052 & 1.132 & $-0.704^{***}$ & 0.047 & 0.495 \\
$DC_1$: digital payments & $0.138^{*}$ & 0.059 & 1.148 & 0.057 & 0.042 & 1.059 \\
$DC_2$: digital transfers & $0.135^{*}$ & 0.057 & 1.145 & $-0.001$ & 0.059 & 0.999 \\
$FI_1 \times DC_1$ & $-0.186^{*}$ & 0.080 & 0.830 & $-0.161^{*}$ & 0.066 & 0.851 \\
$FI_2 \times DC_2$ & $0.617^{***}$ & 0.093 & 1.853 & $0.394^{***}$ & 0.101 & 1.483 \\
Inflation & 0.026 & 0.044 & 1.026 & $-0.016$ & 0.016 & 0.984 \\
Unemployment & $-0.131^{*}$ & 0.063 & 0.877 & 0.043 & 0.069 & 1.044 \\
GDP growth & $0.055^{**}$ & 0.021 & 1.056 & $0.148^{**}$ & 0.050 & 1.159 \\
Age & $-0.002$ & 0.002 & 0.998 & $0.013^{***}$ & 0.002 & 1.013 \\
Male & $-0.244^{***}$ & 0.047 & 0.783 & $0.460^{***}$ & 0.042 & 1.585 \\
\midrule
Controls, country \& wave FE & \multicolumn{3}{c}{Yes} & \multicolumn{3}{c}{Yes} \\
\bottomrule
\end{tabular}
\caption{Structural change: split-sample estimates before and after the COVID-19 pandemic. A Chow test rejects parameter constancy across the two periods ($p<0.001$). Education and income dummies included; HC1 standard errors clustered by country. $^{***}p<0.001$, $^{**}p<0.01$, $^{*}p<0.05$.}
\label{tab:covid}
\end{table}

Three contrasts stand out. First, borrowing flips sign. Before 2020 it is weakly positive (odds ratio 1.13), consistent with credit functioning as liquidity access during the recovery and digital-expansion years; afterwards it turns sharply negative (odds ratio 0.49), the signature of distress borrowing in a shock regime. Second, the digital main effects, which are positive and individually significant before the pandemic --- the period in which digital finance was actively unlocking access --- lose significance entirely afterwards, while the borrowing-by-transfers complementarity persists in both regimes (0.62 and 0.39). Third, the saving coefficient rises from 0.71 to 1.10, so that in the crisis period a standard-unit saving advantage triples the odds of resilience. Together with the macro pattern --- unemployment significant before the pandemic, growth positive in both periods and strongest during the recovery, and inflation null throughout --- the picture is one of consumption smoothing reasserting itself: when the shock regime arrives, buffers are what protect households, and leverage is what marks them as fragile. The gender pattern also reverses: men trail women conditionally before 2020 but hold a sizeable advantage in the pandemic-era waves, suggesting that the crisis eroded women's relative resilience, in line with the gendered impacts of the pandemic documented in the Findex programme \citep{demirguckunt2022,sakyinyarko2022}.

\section{Discussion}
\label{sec:discussion}

The results speak directly to the three theoretical layers developed in Section~\ref{sec:theory}.

At the behavioural layer, the sharp divergence between the saving and borrowing dimensions vindicates the disaggregated treatment of financial inclusion. The financial capability framework \citep{sherraden2013} predicts that welfare gains flow from the active, skilled use of appropriate instruments rather than from access per se, and the data agree: the saving trait --- capturing actual buffer-building behaviour --- dominates every specification, while account-adjacent borrowing is, on average, a marker of vulnerability. This echoes and extends the single-country and two-wave findings of \citet{klapper2020}, \citet{hamid2023}, and \citet{verma2025} to a five-wave, 31-country panel with cross-country comparable latent scores.

The interaction structure gives empirical content to financial friction theory. If digital capability mattered as a generic skill endowment, it would enter directly; it does not. It matters precisely where \citet{stiglitz1981} locate the deepest frictions: in the credit relationship. Digital transfer capacity --- a verifiable income stream arriving through formal digital rails --- plausibly relaxes both screening and disbursement frictions, allowing borrowing to serve its textbook smoothing function instead of signalling distress. This is precisely the mechanism identified in the experimental digital-credit literature, where loans and transfers delivered over mobile rails improve shock-coping without displacing other sources of credit \citep{suri2021,riley2018}. That this interaction is large, positive, and stable across measurement strategies, specifications, subgroups, and structural regimes makes it the most robust moderation result in the paper. The modest negative saving-by-payments interaction is the asymmetric counterpart: frictionless payment technology, whatever its transactional benefits, slightly erodes the buffer-accumulation channel, a pattern reminiscent of the liquidity temptations and debt-trap risks documented in the digital-finance literature \citep{wang2023,vik2024,yue2022}. Digital capability, in short, is neither a substitute for inclusion nor an unconditional complement; it is a friction-reducing technology whose payoff depends on which friction binds.

At the macroeconomic layer, the estimates align with the consumption-smoothing reading of resilience \citep{friedman1957,modigliani1954}. Unemployment exposure --- the archetypal transitory income shock --- consistently depresses resilience, corroborating survey-based evidence on income shocks \citep{kulshreshtha2023,bottazzi2023}, while favourable growth conditions strengthen it, echoing the cross-country literature that links aggregate performance to household financial security \citep{neaime2018,khan2022,daud2023}. The null on inflation is more nuanced: theory offers channels running in both directions, since price growth erodes the real value of nominal buffers but also the real burden of debt \citep{bottazzi2023}, and within this card-holding population the two appear to offset once country and wave heterogeneity are absorbed.

At the dynamic layer, the structural break confirms that pooled coefficients average over genuinely different regimes. The pre-pandemic pattern --- positive digital main effects, weakly positive borrowing --- matches the digital-expansion narrative in which fintech diffusion was actively unlocking the value of inclusion \citep{yang2024,zou2024,kasshanna2022}. The post-2020 pattern --- intensified saving effects, strongly negative borrowing, vanishing digital main effects --- is the empirical signature of a shock regime in which the demand for smoothing overwhelms the access-expansion margin \citep{demirguckunt2022}. Notably, the borrowing-by-transfers complementarity survives the break, which suggests that digital transfer infrastructure is not a fair-weather amenity but a structural feature of resilient credit relationships.

Several limitations bound these conclusions. The design is repeated cross-sections, not a panel of individuals, so estimates describe conditional associations rather than within-person causal effects; the filtering to card holders, necessary for cross-wave comparability of digital behaviour, means the results characterise the digitally exposed population rather than the fully excluded poor. Latent scores, while placed on a common IRT metric, inherit the coarseness of binary Findex items; the differential item functioning results reported above motivate the IRT calibration precisely because raw responses are not directly comparable across countries. The sparse-PCA macro components summarise two-year windows and should be read as regime indicators rather than structural elasticities; their sign interpretation follows the component loadings. A further extension, envisaged at the design stage but left to future work, would benchmark households' economic vulnerability against their technical efficiency in income generation within a stochastic-frontier framework, linking financial resilience to the efficiency with which resources are converted into buffering capacity. Finally, although inference rests on country-clustered robust standard errors, the moderate number of clusters counsels some caution, and complementary bootstrap inference over the country dimension \citep{austin2020} is a natural extension currently in progress.

\section{Conclusion}
\label{sec:conclusion}

Using five harmonised waves of the Global Findex Database across 31 economies, this paper demonstrates that financial resilience is shaped not by financial inclusion in the aggregate, but by the particular mix of financial behaviours and technologies through which inclusion occurs. Across specifications, time periods, and population subgroups, saving-based inclusion consistently emerges as the strongest and most reliable foundation of resilience. By contrast, borrowing-based inclusion is generally associated with greater vulnerability, except where digital transfer infrastructure enables credit to function as an effective consumption-smoothing mechanism; this interaction represents the paper's most robust and policy-relevant finding. Digital capability alone offers little protection; its value lies in its ability to alter the conditions under which households save, borrow, and manage financial shocks. The pandemic further revealed the contingent nature of these relationships, strengthening the importance of financial buffers, amplifying the risks associated with leverage, and reducing the direct contribution of digital access to resilience outcomes.

These findings carry three important policy implications. First, financial inclusion strategies should be assessed not simply by the extent of access they generate, but by the composition of inclusion they promote, with greater emphasis on saving instruments where resilience is the primary objective. Second, investments in digital government-to-person payment and wage-digitisation infrastructure can generate a dual benefit: expanding participation in the formal financial system while enhancing the resilience value of credit for already included households. Third, policy-makers should recognise the regime shift that occurs during periods of systemic stress; when shocks emerge, strengthening and rebuilding household financial buffers is likely to be more effective than expanding access at the margins. Ultimately, the evidence suggests that the central question is not whether households are financially included, but how they are included. Financial resilience depends less on access alone than on the institutional and technological arrangements that convert access into the capacity to withstand economic shocks.

\section*{Data availability}
The individual-level Global Findex microdata analysed in this study are publicly available from the World Bank Global Findex Database (\texttt{https://www.worldbank.org/en/publication/globalfindex}). The macroeconomic indicators are drawn from the World Bank World Development Indicators, supplemented by official national sources. The harmonisation and estimation code required to reproduce the analysis will be deposited in a public repository upon acceptance, in line with the journal's replication policy.

\section*{Declaration of generative AI and AI-assisted technologies in the manuscript preparation process}
During the preparation of this work the authors used Claude Opus 4.8 (Anthropic) in order to assist with drafting and language editing, to support code development for the statistical analysis, and to help synthesise and refine ideas. After using this tool, the authors reviewed and edited the content as needed and take full responsibility for the content of the published article.

\appendix

\section{Measurement diagnostics}
\label{app:irt}

Table~\ref{tab:irtparams} reports the estimated slope (discrimination) parameters from the two-dimensional IRT models. Discrimination varies widely across items: the digital payment items (dc1, dc2) discriminate two to four times more sharply than the transfer items (dc4, dc5) and the inclusion items, contradicting the equal-weight assumption of sum scoring. Differential item functioning tests \citep{chalmers2016} reject cross-country parameter equivalence for all eight items (all adjusted $p < 0.001$), motivating the IRT calibration used in the main analysis.

\begin{table}[t]
\centering
\small
\begin{tabular}{lrrr}
\toprule
Item & $a_1$ & $a_2$ & $b$ \\
\midrule
dc1: online transactions & 3.676 & --- & 1.591 \\
dc2: receive money digitally & 3.995 & --- & 1.646 \\
dc4: government transfer digitally & --- & 1.584 & 1.351 \\
dc5: wage received digitally & --- & 2.165 & 1.857 \\
fi1: informal saving & 1.475 & --- & --- \\
fi2: formal saving & 1.168 & --- & --- \\
fi3: borrow from institution & --- & 0.990 & --- \\
fi4: borrow from family/friends & --- & 0.984 & --- \\
\bottomrule
\end{tabular}
\caption{IRT discrimination ($a$) and difficulty ($b$) parameters, two-dimensional models for digital capability and financial inclusion. RMSEA: 0.063 (financial inclusion), 0.068 (digital capability).}
\label{tab:irtparams}
\end{table}

\bibliographystyle{elsarticle-harv}
\bibliography{references}

\end{document}